\documentclass[sigconf]{acmart}
\newcommand{\papertitle}{Specifying and Verifying Properties of Numerical Schemes}
\newcommand{\shorttitle}{Verifying Properties of Numerical Schemes}
\newcommand{\authorname}{Aditya Rastogi}
\newcommand{\authorinstitute}{Quetic}
\newcommand{\authorcity}{Barcelona}
\newcommand{\authorcountry}{Spain}
\newcommand{\authoremail}{aditya@quetic.com}

\newcommand{\artifactbase}{https://github.com/thunderInfy/verifier-physics/tree/d95dd93238ca7dce9dbd975f4f0ad31a95df5534}

\setcopyright{none}
\acmYear{2027}
\acmDOI{}
\acmISBN{}
\acmConference[SCLIT '27]{11th Symposium on Computer Languages, Implementations and Tools}{March 2027}{Kyoto, Japan}
\renewcommand\footnotetextcopyrightpermission[1]{}
\usepackage{tabularx}
\newcommand{\V}{\textsf{\small VERIFIED}}
\newcommand{\R}{\textsf{\small REFUTED}}
\newcommand{\U}{\textsf{\small UNKNOWN}}
\newcommand{\M}{\textsf{\small MALFORMED}}
\newcommand{\nr}{\textsf{\small NOT\_REFUTED}}
\newcommand{\real}{\mathbb{R}}

\newcommand{\abs}[1]{\lvert #1\rvert}
\newcommand{\mono}{\texttt{monotone\_under\_cfl}}

\AtBeginDocument{\lefthyphenmin=2\righthyphenmin=3}
\newcommand{\supplementlink}{\url{https://github.com/thunderInfy/verifier-physics/blob/4dd3467d857e239360469bf3c3e544da89e2e18f/papers/sclit-2027/claim_kinds_supplement.pdf}}
\fancypagestyle{resourcefooters}{%
  \fancyhf{}%
  \fancyfoot[L]{\ifnum\value{page}=1\relax
    \footnotesize Code available at \url{https://github.com/thunderInfy/verifier-physics}%
  \fi}%
  \fancyfoot[C]{%
    \ifnum\value{page}=2\relax
      \parbox[t]{\textwidth}{\centering
        \fontsize{6.5}{8}\selectfont Supplementary material available at \supplementlink\par
        \scriptsize\thepage}%
    \else
      \ifnum\value{page}=1\relax\footnotesize\else\scriptsize\fi\thepage
    \fi}%
}
\newtheorem{proposition}{Proposition}
\begin{document}
\title[\shorttitle]{\papertitle}
\author{\authorname}
\affiliation{\institution{\authorinstitute}\city{\authorcity}\country{\authorcountry}}
\email{\authoremail}

\begin{abstract}
We present a specification language for claims about numerical
schemes. A \emph{claim template} fixes the quantifiers, parameters
and admissible inputs for a named property. Given an update
formula, our checker uses exact rational arithmetic to verify
or refute a claim and reports when it cannot decide. We consider
a universal claim verified only if its domain is nonempty and
the claim holds for every admissible input. Lean checks
selected proofs. For the local-speed Rusanov flux on Burgers'
equation, we prove that the largest Courant bound for
componentwise monotonicity is \(1/3\). In a comparison with Z3
and cvc5, 428 of 486 generated cases agreed, one agreed only
on a weaker statement and 57 were inconclusive.
We evaluated the checker against 63 published claims under
selected interpretations. The checker agreed with the sources
in 56 cases and left four undecided. The three discrepancies
concerned an unstated Courant bound, conflicting values of a
strong stability preserving (SSP) coefficient and the choice of representation of a Runge--Kutta
method.
\end{abstract}
\ccsdesc[500]{Software and its engineering~Formal software verification}
\keywords{specification languages, numerical schemes, exact arithmetic, certificates, Lean}
\maketitle
\pagestyle{resourcefooters}
\thispagestyle{resourcefooters}
\hypersetup{pdfauthor={\authorname},pdftitle={\papertitle}}

\section{Introduction}

A proof that a numerical scheme is monotone for sufficiently
small time steps leaves a practical question for anyone
implementing the scheme. How small is sufficiently small?

Consider a scheme that updates each grid cell using its value
and those of its two neighbors. The update is \emph{monotone}
if increasing any one of these three inputs while holding the
others fixed cannot decrease the updated value. To check this
claim mechanically, we need to specify which inputs are
admissible and which quantities the scheme recomputes when
an input changes.

Mishra, Fjordholm and Abgrall describe the Rusanov scheme as
monotone and refer to an earlier proof for Lax--Friedrichs
\cite[Sec.~4.4.4]{mishranotes2023}. They give no explicit bound
for Rusanov. The earlier proof holds the viscosity fixed,
whereas the Rusanov flux recomputes it from the local wave
speed at each interface.

For Burgers' equation, carrying over the earlier
Courant--Friedrichs--Lewy (CFL) bound~\cite[p.~39, Eq.~(4.10)]{mishranotes2023}
would give
\(\lambda\max_j |u_j|\le 1/2\), where \(u_j\) is the value in
cell \(j\) and \(\lambda=\Delta t/\Delta x\).
If we fix the two neighbors of a grid cell at \(-0.4\) and set
\(\lambda=1\), both input triples \((-0.4, 0.4, -0.4)\) and
\((-0.4, 0.5, -0.4)\) satisfy the CFL bound of \(1/2\).
After one time step, the Rusanov scheme updates the central
cell from \(0.4\) to \(0.08\) in the first case and from \(0.5\) to
\(0.05\) in the second. Thus, increasing the initial value of the
central cell decreases its value at the next time step, violating
monotonicity.

For Burgers' equation, the Rusanov scheme takes the larger
absolute value of the two neighboring states as the wave
speed at each interface. Increasing the central value therefore
raises the speed at both interfaces from \(0.4\) to \(0.5\).
If we instead hold the speed fixed at \(0.4\), the updated central
value rises from \(0.08\) to \(0.14\).

This example illustrates a difficulty in verifying claims about
numerical schemes. A seemingly straightforward statement about
monotonicity depends on the precise update formula, the admissible
inputs and the quantities held fixed during the comparison.
These details are often left implicit in mathematical prose, yet
each can affect the validity of the claim.

\begin{figure*}[t]
\centering
\includegraphics[width=\linewidth]{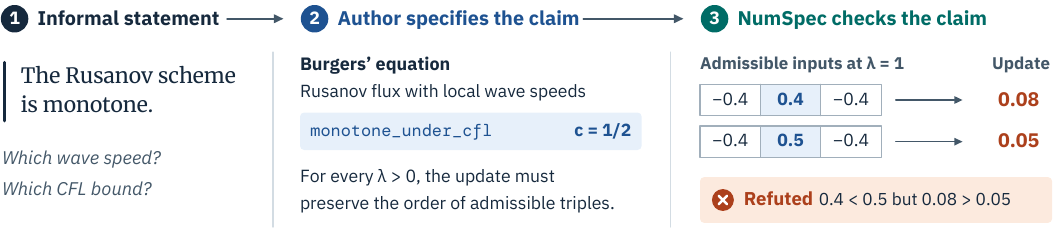}
\caption{From a statement to a checkable claim. The author chooses the local-speed Rusanov flux and a CFL bound of \(1/2\). NumSpec finds two admissible inputs whose updates reverse their order, refuting this interpretation.}
\Description{The author specifies monotonicity for Burgers with a chosen wave speed rule and bound. At a step ratio of one, increasing the central input from 0.4 to 0.5 lowers its update from 0.08 to 0.05.}
\label{fig:statement}
\end{figure*}

To make these assumptions explicit, we introduce \emph{NumSpec},
a specification language for claims about numerical schemes,
together with a checker that uses exact rational arithmetic to
verify or refute them. A user supplies the update
formula and selects a claim template. For the Rusanov update
above, the checker returns a counterexample at \(1/2\) (Figure~\ref{fig:statement}) and
verifies monotonicity at \(1/3\). Only the bound in \mono{}
changes. Section~\ref{sec:rus} proves that \(1/3\) is sharp.

The language provides 47 claim templates for schemes,
reconstructions and iterated updates. We follow one claim from
its specification to a proof in Lean, compare the checker with
two SMT solvers, audit 278 benchmark verdicts and examine how
alternative readings of published claims affect the results.

\section{Claim templates and their semantics}\label{sec:lang}

\subsection{Expressing Claims in NumSpec}

Consider a scalar conservation law \(u_t+f(u)_x=0\). A
three-point finite-volume scheme~\cite{leveque2002} with numerical flux \(F\) maps
the left, central and right cell values to
\begin{equation}
 H_\lambda(a,b,d)=b-\lambda\bigl(F(b,d)-F(a,b)\bigr),
 \qquad \lambda=\Delta t/\Delta x .
 \label{eq:update}
\end{equation}
In NumSpec, the user specifies a numerical scheme once and lists
the properties they wish to verify. For example, the following
specification describes the Rusanov scheme for Burgers' equation
and asks whether it is consistent with the physical flux and
monotone under a CFL bound of \(1/3\).
\begin{verbatim}
{"name": "Burgers", "pde": {"flux": "u^2/2"},
 "scheme": {"numerical_flux":
 "(uL^2+uR^2)/4-max(abs(uL),abs(uR))*(uR-uL)/2"},
 "named_claims": ["consistent", "monotone_under_cfl"],
 "claims": {"monotone_cfl": "1/3"}}
\end{verbatim}
The expression grammar includes rational constants, arithmetic,
powers and square roots. The encoding of \(\abs{x}\) is
\(\sqrt{x^2}\), and maxima and minima reduce to absolute values.
Rational parameters are supplied as strings (e.g., \texttt{"1/3"})
to preserve their exact values and avoid rounding errors during
JSON parsing.

A numerical flux is consistent if it reproduces the physical
flux whenever the states on both sides of an interface are
identical~\cite[Def.~4.6]{mishranotes2023}. Accordingly, NumSpec
checks whether \(F(u,u)=f(u)\) for every admissible \(u\).

For a given step ratio
\(\lambda\) and CFL bound \(c\), the set of admissible input triples is
\[
  D_{\lambda,c}=\{u\in\real^3:\lambda\abs{f'(u_j)}\le c
                              \text{ for }j=1,2,3\}.
\]
The monotonicity claim requires the update to preserve the
componentwise ordering of any two admissible input triples.
The template \mono{} with parameter \(c\) expresses
this requirement as
\begin{equation}
 \forall\lambda>0,\ \forall u,v\in D_{\lambda,c},\quad
 u\le v\ \Longrightarrow\ H_\lambda(u)\le H_\lambda(v).
 \label{eq:mon}
\end{equation}
Both triples must satisfy the same bound at the same step ratio. Any speed that occurs in
the formula for \(F\) is evaluated afresh at each argument.

A registry specifies each template's quantifiers and where to
find its parameters. For \mono{}, the CFL bound \(c\) comes
from the field \texttt{claims.monotone\_cfl}.

The Python checker, SMT encoder and Lean statement generator
each implement the registry's prose definition separately.
A new template requires a definition and at least one check
whose condition is necessary, sufficient or both.

\subsection{Domains and undefined expressions}\label{sec:domain}

If no input satisfies the assumptions of a universal claim, the
claim holds vacuously. NumSpec therefore verifies a universal claim only
when at least one admissible input exists and every such input
satisfies the property \(P\). The predicate \(D(x)\) captures the
claim's assumptions and any additional restrictions the check
imposes on the time step. The verification condition is
\[
   \bigl(\exists x\,D(x)\bigr) \;\land\;
   \forall x\,\bigl(D(x)\Rightarrow P(x)\bigr).
\]

For linear advection with speed \(a\), the Lax--Friedrichs
update preserves nonnegative cell values when both weights
\((1\pm\nu)/2\) are nonnegative. This holds for every Courant
number \(\nu=a\lambda\) in \([-1,1]\). The interval includes
zero, yet the flux contains \(1/\lambda\).

For \(\lambda\ne0\), the factor \(\lambda\) in~\eqref{eq:update}
cancels the denominator. The resulting polynomial extends to
zero, where the update averages the neighbors. NumSpec checks
the polynomial on the full interval and requires at least one
step at which the original flux is defined. For \(a\ne0\), the
interval \([0,0]\) thus fails for Lax--Friedrichs but is
admissible for an upwind flux defined at zero.

NumSpec reports \M{} if it establishes that the domain is
empty or that a required expression is undefined at an admissible
input. If it cannot determine whether an admissible input
exists, it reports \U{}. Section~\ref{sec:controls} describes
the controls that motivated these rules.

\begin{figure*}[t]
\centering
\includegraphics[width=\linewidth]{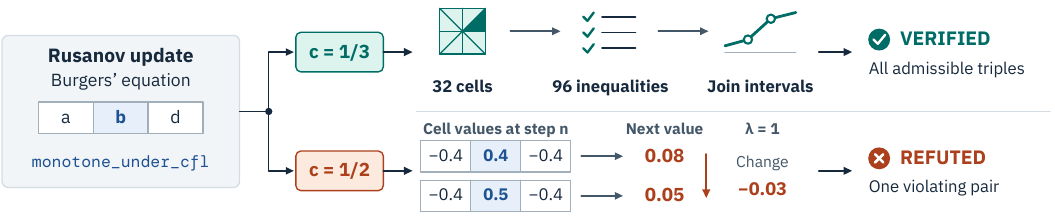}
\caption{NumSpec checks monotonicity of the local-speed Rusanov update at two CFL bounds. At \(c=1/3\), the proof covers all admissible inputs. At \(c=1/2\), increasing the central value lowers its update for the pair shown.}
\Description{The upper branch verifies three derivative inequalities on each of 32 cells and joins the intervals. The lower branch gives two ordered triples whose outputs are in reverse order.}
\label{fig:rusanov-bounds}
\end{figure*}

\section{Checking a claim}\label{sec:checker}

\subsection{Logical relationships between checks and claims}

Each check tests a condition \(Q\) that is necessary, sufficient
or both for the claim \(P\) (Table~\ref{tab:rule}). Passing a
necessary test alone yields \nr{}. Failure of a sufficient
test alone yields \U{}.

\begin{table}[t]
\caption{What an exact check establishes once its prerequisites
hold. A necessary condition can hold while the claim fails.}
\label{tab:rule}
\centering
\begin{tabular*}{\columnwidth}{@{\extracolsep{\fill}}lll@{}}
\toprule
Condition \(Q\) for claim \(P\) & \(Q\) holds & \(Q\) fails\\
\midrule
Sufficient, \(Q\Rightarrow P\) & \V & \U\\
Necessary, \(P\Rightarrow Q\) & \nr & \R\\
Equivalent, \(P\Leftrightarrow Q\) & \V & \R\\
\bottomrule
\end{tabular*}
\end{table}

For example, a total variation diminishing (TVD) scheme never
increases the sum of the absolute differences between neighboring
values. On a periodic grid this sum is
\(\operatorname{TV}(u)=\sum_i|u_{i+1}-u_i|\).
The claim requires \(\operatorname{TV}(u^{n+1})\le
\operatorname{TV}(u^n)\) for every admissible grid and step.

Harten's conditions suffice to establish TVD
\cite{harten1983,sweby1984}. If they fail, a second check can
still refute TVD by finding a single periodic grid on which
variation increases. Conversely, observing no increase on one
grid settles only that instance.

\subsection{Determining the verdict}

The \emph{judge} combines results using a table that records
each check's logical relation to the claim, its prerequisites
and the supporting theorem. For example, monotonicity can
support convergence to the entropy solution only if the checker
also establishes conservation and consistency.

One exact check can settle a claim even if others are inconclusive.
The judge flags conflicting verdicts and gives \M{} precedence
over all other results. The report names the decisive checks
and lists any remaining assumptions.

The judge reports empirical evidence separately. Observing the
expected convergence rate on a smooth test problem cannot
establish it for every admissible input.

\subsection{Checking counterexamples and proofs}

Most exact refutations supply a rational counterexample. A
separate module substitutes the proposed values into the
original specification using exact arithmetic to confirm the
violation. This separates the search for a witness from its
validation~\cite{mcconnell2011}. Other refutations use an
isolating interval or a family of steps.

For selected proof obligations, a Python module generates a
theorem statement and a proof planner constructs a candidate
proof. Lean~4 with Mathlib~\cite{lean4,mathlib2020} checks
the resulting declaration. The program running Lean also
checks which axioms the proof uses.

For numerical schemes, the judge determines the verdict.
A Lean proof supports it only as far as the theorem extends.
For Rusanov, proving monotonicity on each polynomial branch
still leaves the boundaries between branches to check
(Section~\ref{sec:rus}).

\section{A sharp bound for the Rusanov update}\label{sec:rus}

The example in Section~1 rules out a CFL bound of \(1/2\).
How far must we reduce the bound to guarantee monotonicity?
For Burgers' equation, \(f(u)=u^2/2\), the local-speed Rusanov
flux~\cite{rusanov1961} is
\begin{equation}
 F(p,q)=\frac{p^2+q^2}{4}-\frac{M(p,q)}{2}(q-p),
 \quad M(p,q)=\max\{\abs p,\abs q\}.
 \label{eq:rus}
\end{equation}

With both neighbors at \(-0.4\) and \(\lambda=1\), the update is
\[
 H_1(-0.4,b,-0.4)=b-\max\{0.4,\abs b\}(b+0.4).
\]
As \(b\) rises from \(0.4\) to \(0.5\), the subtracted term rises from
\(0.32\) to \(0.45\). It grows by \(0.13\) while \(b\) grows by only
\(0.10\), so the update falls by \(0.03\).

\subsection{Checking a proposed CFL bound}

NumSpec checks the bound \(c\) supplied in the specification.
The checker finds counterexamples at \(c=1\), \(1/2\) and
\(0.334\). At \(c=1/3\), it verifies monotonicity. Figure~\ref{fig:rusanov-bounds} contrasts the proof at \(1/3\) with the counterexample at \(1/2\). The proof
must cover every admissible triple and every \(\lambda>0\).

For Burgers' equation, the domain \(D_{\lambda,c}\) is the box
\(B_{\lambda,c}=[-c/\lambda,c/\lambda]^3\). Scaling the inputs
by \(\lambda\) maps every such box to \([-c,c]^3\). Since the flux
is homogeneous of degree two under positive scaling,
\(\lambda H_\lambda(a,b,d)=G(\lambda a,\lambda b,\lambda d)\), where
\begin{align*}
 G(x,y,z)={}&y+(x^2-z^2)/4\\
 &+\tfrac12 M(y,z)(z-y)-\tfrac12 M(x,y)(y-x).
\end{align*}
Positive scaling preserves order, so it suffices to check \(G\)
on this single box.

The absolute values and maxima in \(G\) determine where its
formula changes. Each of the three coordinates has two possible
signs, and each interface has two choices for the larger magnitude.
These choices give \(2^3\cdot 2^2=32\) closed cells. On each cell,
\(G\) agrees with a quadratic polynomial.

At \(c=1/3\), the checker certifies that all three partial
derivatives of each cell polynomial are nonnegative. For each
of these 96 inequalities, a Farkas certificate expresses the
derivative as a nonnegative constant plus a nonnegative linear
combination of the cell constraints~\cite{farkas1902}.

For example, on the cell \(0\le x,z\le y\le 1/3\), the derivative
with respect to the central value has the certificate
\[
  1-2y+\frac{x+z}{2}
   =\frac13+\frac{x}{2}+\frac{z}{2}+2\left(\frac13-y\right).
\]
Every term on the right is nonnegative on this cell. To establish
monotonicity on the whole box, we also need to show what happens
when an input crosses a cell boundary.

\subsection{Sharpness of the CFL Bound}

The following argument gives a common derivative bound for all
32 cells and constructs a counterexample for every \(c>1/3\).
We make no claim of priority for the bound.

\begin{proposition}\label{prop:sharp}
For \(\lambda>0\) and \(c\ge0\), the Rusanov update
\(H_\lambda\) is componentwise nondecreasing on
\(B_{\lambda,c}\) if and only if \mbox{\(c\le1/3\)}.
\end{proposition}

\begin{proof}
We first show that the two neighbors impose no restriction
on \(c\). On each cell, \(\sigma_t\in\{-1,1\}\) denotes the
chosen sign of \(t\), so \(\abs t=\sigma_t t\). All derivatives
below are those of the polynomial on that cell.

When \(M(x,y)=\abs y\) is the chosen branch, the derivative
with respect to \(x\) is \((x+\abs y)/2\ge0\). On the other
branch it is
\[
 x/2+\abs x-\sigma_x y/2\ge(\abs x-\abs y)/2\ge0.
\]
The same conclusion holds for \(z\) by the symmetry
\(G(x,y,z)=-G(-z,-y,-x)\).

The restriction on \(c\) comes from the central value \(y\),
which affects both interface speeds. The derivative of
\(M(y,z)(z-y)\) with respect to \(y\) is either \(-\abs z\) or
\(\sigma_y z-2\abs y\), both at least \(-3c\). The derivative
of \(M(x,y)(y-x)\) is either \(\abs x\) or
\(2\abs y-\sigma_y x\), both at most \(3c\). Hence
\[
 \partial_yG\ge 1+\tfrac12(-3c)-\tfrac12(3c)=1-3c.
\]

For \(c\le1/3\), all three derivatives are therefore nonnegative
on each cell. If we hold two coordinates fixed, the third ranges
over finitely many intervals on each of which one polynomial
applies. The mean value theorem gives monotonicity on each
interval. Adjacent polynomials agree at their common endpoint
because both evaluate to \(G\) there. Thus \(G\) is nondecreasing
along each coordinate line. Increasing the coordinates in turn
proves the claim for any two ordered triples.

For \(c>1/3\), we choose \(a=(3c+1)/6\), halfway between
\(1/3\) and \(c\). The triples \((-a,a,-a)\) and \((-a,c,-a)\)
are ordered and both lie in \([-c,c]^3\). Throughout
\(a\le y\le c\), both interface speeds equal \(y\), so
\(G(-a,y,-a)=y-y(y+a)\). The change in the update is
\begin{align*}
 G(-a,c,-a)-G(-a,a,-a)
   &=(c-a)(1-c-2a)\\
   &=-(c-1/3)^2<0.
\end{align*}
For any \(\lambda>0\), dividing both triples by \(\lambda\)
gives an ordered pair in \(B_{\lambda,c}\) for which \(H_\lambda\)
decreases by \((c-1/3)^2/\lambda\).
\end{proof}

\subsection{Formal Verification in Lean}

At \(c=1/3\), Lean checks that the 32 closed cells cover the box
and that each cell polynomial agrees with the Rusanov update
on its cell. Along each coordinate line, Lean checks the supplied
derivatives against the derivatives of the corresponding
univariate polynomials and joins the intervals. The resulting
theorem, \texttt{u7\_monotone3}, establishes~\eqref{eq:mon} for
every \(\lambda>0\). Monotonicity for \(0\le c<1/3\) then
follows by inclusion, since
\(B_{\lambda,c}\subseteq B_{\lambda,1/3}\).

A second theorem, \texttt{s0\_monotonicity\_sharp}, establishes
that for every real \(c>1/3\), monotonicity fails at
\(\lambda=1\). This single step ratio suffices to refute the
universal claim~\eqref{eq:mon}. The scaling argument in the
proof above extends the counterexample to every \(\lambda>0\).

Lean also checked that the generated theorem at \(c=1/3\)
implies an independently written statement using \(\max\) and
absolute values (Section~B of the supplement).
\section{Evaluation}\label{sec:eval}

\subsection{Comparison with two SMT solvers}\label{sec:diff}

Before the experiment we fixed the generator and comparison
rules. With seed 20261201 we generated 486 cases covering eight
of the 27 scheme templates then available, plus 30 controls
(Section~\ref{sec:controls}). We excluded claims about classes
of methods.

We varied formulas and parameters, sometimes reversing a sign
or omitting a time-step factor. Most cases involved viscosity-based
schemes (204), Lax--Wendroff (136) or upwind schemes (95).

A separate encoder shares the checker's parser and translates
each test into a universal formula over the reals.
Z3~\cite{z3} and cvc5~\cite{cvc5} each had 60 seconds per
initial query to find a counterexample. We checked rational
assignments by exact substitution.

We counted an agreement when at least one solver decided the
formula and all solvers that decided it supported the checker's
verdict under the rules in Table~\ref{tab:rule}.

\begin{table}[t]
\caption{Solver comparison by logical relation, excluding 30
controls. The weaker result concerns a single periodic grid.}\label{tab:solver}
\centering\setlength{\tabcolsep}{3.8pt}
\begin{tabular*}{\columnwidth}{@{\extracolsep{\fill}}lrrrr@{}}
\toprule
Formula & Cases & Agree & Weaker only & Inconclusive\\
\midrule
Equivalent &430&410&0&20\\
Sufficient for TVD &40&8&0&32\\
Necessary for TVD &16&10&1&5\\
\midrule
Total &486&428&1&57\\
\bottomrule
\end{tabular*}
\end{table}

Solver results supported 428 verdicts and contradicted none
(Table~\ref{tab:solver}). Both solvers decided 414 of those
cases. In seven cases a solver reported satisfiability
without a rational assignment we could check. The checker
supplied its own exact counterexamples.

Of the 57 inconclusive comparisons, 32 involved a failed
sufficient condition for TVD. Failure alone leaves TVD open. The checker verified TVD in five of these cases
and refuted it in 27. In five further cases both solvers
timed out on fixed grids.

The checker returned \U{} in the remaining 20 cases.
Nine entropy inequalities required division by a sum, which
the symbolic procedure could not handle. Two positivity
searches started where the flux was undefined.

The other nine cases exposed an encoding error. We placed a
prerequisite for entropy pairs in the conclusion of the
implication, so invalid pairs appeared to refute the claim.
Table~\ref{tab:solver} retains the original results.

\subsection{Controls for vacuous success}\label{sec:controls}

We designed 30 controls to test for vacuous
success~\cite{beer2001} and undefined expressions. They give no
estimate of how often these faults occur in practice.

For example, with \(f(u)=2u\) and \(c=-1/2\), the CFL condition
requires \(2\lambda\le-1/2\). No positive step ratio satisfies it.
The solvers found no counterexample because there was no
admissible step to test.

Both solvers found the universal formula valid on all 24 empty
domains. The original checker reported \V{} in 12 cases,
returned \U{} in eight and raised an exception in four.

The other six controls included \(u_R/u_R\) at \(u_R=0\).
Both solvers detected the zero denominator in a separate
query, so we skipped the property query. The checker returned
\U{} in all six.

Rerunning all 516 cases after the fixes changed 50 responses.
The revised checker classified all 30 controls and nine invalid
entropy pairs as \M{} and decided the other eleven cases without
a solver disagreement. Section~C of the supplement records both runs.

\subsection{Evidence Supporting Verification Results}\label{sec:audit}

We audited 278 verdicts from 107 inputs, counting repeated
specifications separately across suites. We included later
proofs only for identical input files. The audit covered
161 positive verdicts, 78 exact refutations, 27 empirical
results and 12 undecided claims. Section~D of the supplement
gives the breakdown by template.

Of the positive verdicts, 51 relied on Python alone. For two
more, Lean checked individual cells and Python checked coverage.
Lean proved monotonicity on the full domain in eight cases.
Four others used monotonicity in a convergence argument whose
conclusion Lean did not check. Two proofs established a local
maximum principle and three established positive water depth
at every step.

For the remaining 91 verdicts, we compared the domains in Lean
and Python. They matched directly in 37 cases and under the
convention \(\lambda>0\) in another 43.

Eleven theorems covered narrower domains.
Eight excluded only \(\nu=0\). In the other three, the checker
tested Lax--Friedrichs positivity over \([-1,1]\). The Lean
statement assumed \(\lambda>0\), so \(\nu=a\lambda\) had the
sign of \(a\). Lean covered only half the interval, excluding
zero. Exact polynomial checks covered the rest.

Of the 78 exact refutations, Lean proved that a witness violated
the claim in 47 cases. In seven more, Lean checked only the step
identities used in a necessary test. The remaining 24 had no
Lean proof.

\subsection{Reading published claims}\label{sec:published}

We screened sections of 14 sources and identified 64 claims
in nine of them. We deliberately included the Rusanov example
and excluded 102 eligible textbook entries under a preset cap.
The 64 claims yielded 125 \emph{readings}, each formalizing
one interpretation, part or instance of a claim. A successful
check of one instance establishes the property only for that member.

We recorded our intended interpretations before running the
checker and matched them to reading identifiers afterwards.
Agreement required all selected readings to agree with the
source. A single disagreement took precedence over any open
reading. Otherwise an undecided reading left the claim open.
One SSP claim specified no tolerance for an approximate
comparison, so we could not select a reading.

\begin{table}[t]
\caption{Agreement with published sources. The readings cover
all 64 claims. The claim counts include only the 63 for which
we selected an interpretation.}\label{tab:readings}
\centering\setlength{\tabcolsep}{3.8pt}
\begin{tabular*}{\columnwidth}{@{\extracolsep{\fill}}lrrrrr@{}}
\toprule
Source group & Readings & Claims & Agree & Differ & Open\\
\midrule
Notes and papers &48&22&19&1&2\\
Finite-volume texts &27&20&20&0&0\\
SSP sources &50&21&17&2&2\\
\midrule
Total &125&63&56&3&4\\
\bottomrule
\end{tabular*}
\end{table}

Across all 125 readings, 111 verdicts agreed with the source,
eight differed and six remained open. Restricting the comparison
to the selected interpretations gave 56 agreements, three
discrepancies and four open claims out of 63
(Table~\ref{tab:readings}). The three discrepancies had different
causes.

\emph{An unstated CFL bound.}
For the Rusanov claim in Section~1, our selected reading
carried over the bound \(1/2\). Elsewhere the notes refer to a
condition \emph{like} the earlier bound
\cite[p.~51]{mishranotes2023}. This wording allows a smaller
constant. The counterexample rules out \(1/2\), while
Section~\ref{sec:rus} establishes monotonicity at \(1/3\).

\emph{Conflicting SSP coefficients.}
For SSPRK(5,4), Gottlieb et al.~\cite{gks2011} give an effective
SSP coefficient of \(0.377\) in Table~6.1 and \(0.302\) on
p.~23. To restore the unit row sum, we reduced the final
coefficient of the last row by \(10^{-15}\). On this adjusted
tableau the checker bounded the SSP coefficient near \(C=1.5082\).
Dividing by the five function evaluations gives \(0.302\).
Dividing by four reproduces \(0.377\), though we do not know
how the table entry was calculated.

\emph{Different representations of a method.}
In Example~3.2 of the same book, a reducible method is
equivalent to forward Euler. The unreduced tableau contains
a backward step and has radius of absolute monotonicity zero.
The equivalent forward Euler method has radius one. The two
readings therefore ask about different representations.

\emph{Open claims.}
For Godunov consistency, the checker did not simplify the
identically zero residual \(\frac12\sqrt{u^4/4}-u^2/4\).
The available TVD tests could not decide a claim for a nonlinear
flux. For two SSP existence claims, the search found no
qualifying method and could not rule out every member of the
class.

\section{Related work}

Phocus bounds quantities such as the Courant number and total
variation in nonlinear solvers~\cite{laurel2025phocus}.
Gorard and Hakim~\cite{shockconfidence2025} generate solvers
and correctness arguments from a domain-specific language.
Hückelheim et al.~\cite{hueckelheim2017} check generated
finite-difference code against its specification. NumSpec lets
users vary the property and its assumptions while keeping the
update formula fixed.

Symbolic stability analysis~\cite{wirth1980,ganzha1999} uses
techniques such as quantifier elimination to derive stability
regions~\cite{hongliskasteinberg1997,martin2012}. NodePy
analyzes Runge--Kutta and multistep methods~\cite{nodepy2020}.
NumSpec records whether each test can verify a claim, refute
it or do both.

Coq formalizations include a wave-equation scheme
\cite{boldo2010} and one direction of the Lax equivalence
theorem~\cite{tekriwal2021}. Proof assistants can also check
nonlinear inequality certificates~\cite{harrison2007,solovyev2013}.
For Rusanov, we additionally prove that the cells cover the
domain and that monotonicity extends across their boundaries.

\section{Discussion and limitations}

Most checks concern single updates on three-point stencils
for one-dimensional scalar conservation laws. NumSpec also
supports five-point limited advection schemes and a few
properties of \(2\times2\) systems.

The parser accepts more expressions than the symbolic
procedures can handle. For example, divisors are generally
limited to monomials. Nonlinear domains pose a separate
difficulty. A failed search for an admissible input can leave
feasibility undecided.

Floating-point rounding can change the behavior of an update
verified in exact arithmetic. For nonlinear schemes, our study
of global convergence order is empirical.

The checker can establish conservation, consistency and
monotonicity. The implications for limiting solutions that we
draw from Lax--Wendroff~\cite{laxwendroff1960},
Crandall--Majda~\cite{crandallmajda1980},
Lax--Richtmyer~\cite{laxrichtmyer1956} and
Tadmor~\cite{tadmor1987} lie outside the Lean proofs.
For three verdicts, the checker reports strict convexity as
an untested assumption.
All three use \(f(u)=u^2/2\), for which \(f''(u)=1\).

The checker and solver encoder share a parser, so both can
misread the same input. We also trust the table of logical
relations and the judge. Where Python determines cell coverage,
checking a witness separately cannot validate the partition.

A faulty statement generator can lead Lean to prove a theorem
about the wrong update. A previous defect in the batch runner
allowed proof text to affect a later declaration. Filters now
reject the forms we tested, but we have no proof of isolation.

A source may intend a different bound or representation from
the one we formalized. Our choice of sections and the cap on
textbook examples also preclude estimating an error rate for
the literature.

\section{Conclusion}

NumSpec lets a reader state which inputs a numerical scheme
admits, which quantities vary and which property the update
must satisfy. Each check has a specified logical relation to
that property. This lets the checker distinguish, for example,
a failed sufficient test from a counterexample to the claim.

The Rusanov example illustrates what remains for a reader to
decide. For Burgers' equation with local wave speeds, the sharp
CFL bound for monotonicity is \(1/3\). This result rules out
carrying over the earlier bound of \(1/2\), but the source
does not specify a constant. As with the two discrepancies
involving SSP methods, the formal calculation identifies where
the readings diverge. Deciding which reading the author intended
still requires mathematical judgment.

\paragraph{Acknowledgments}
Language models, including Opus 5.5 and OpenAI Codex, assisted
with experimental design and execution, formalization of
published claims, and manuscript preparation.

\AddToHook{cmd/bibitem/before}{\widowpenalty=10000}
\bibliographystyle{ACM-Reference-Format}
\bibliography{references}


\begin{thebibliography}{29}


\ifx \showCODEN    \undefined \def \showCODEN     #1{\unskip}     \fi
\ifx \showISBNx    \undefined \def \showISBNx     #1{\unskip}     \fi
\ifx \showISBNxiii \undefined \def \showISBNxiii  #1{\unskip}     \fi
\ifx \showISSN     \undefined \def \showISSN      #1{\unskip}     \fi
\ifx \showLCCN     \undefined \def \showLCCN      #1{\unskip}     \fi
\ifx \shownote     \undefined \def \shownote      #1{#1}          \fi
\ifx \showarticletitle \undefined \def \showarticletitle #1{#1}   \fi
\ifx \showURL      \undefined \def \showURL       {\relax}        \fi
\providecommand\bibfield[2]{#2}
\providecommand\bibinfo[2]{#2}
\providecommand\natexlab[1]{#1}
\providecommand\showeprint[2][]{arXiv:#2}
\makeatletter
\@ifundefined{NAT@parse@date}{}{\let\NAT@parse@date@orig\NAT@parse@date}
\@ifundefined{NAT@parse@date}{}{\def\NAT@parse@date#1#2#3#4#5#6@@{\NAT@parse@date@orig#1#2#3#4#5#6@@\def\NAT@tempyear{0000}\def\NAT@tempexlab{{?}}\ifx\NAT@year\NAT@tempyear\ifx\NAT@exlab\NAT@tempexlab\def\NAT@date{[n.\,d.]}\else\edef\NAT@date{[n.\,d.]\NAT@exlab}\fi\fi}}
\makeatother

\bibitem[Barbosa et~al\mbox{.}(2022)]%
        {cvc5}
\bibfield{author}{\bibinfo{person}{H. Barbosa}, \bibinfo{person}{C. Barrett},
  \bibinfo{person}{M. Brain}, \bibinfo{person}{G. Kremer}, \bibinfo{person}{H.
  Lachnitt}, \bibinfo{person}{M. Mann}, \bibinfo{person}{A. Mohamed},
  \bibinfo{person}{M. Mohamed}, \bibinfo{person}{A. Niemetz},
  \bibinfo{person}{A. N{\"o}tzli}, \bibinfo{person}{A. Ozdemir},
  \bibinfo{person}{M. Preiner}, \bibinfo{person}{A. Reynolds},
  \bibinfo{person}{Y. Sheng}, \bibinfo{person}{C. Tinelli}, {and}
  \bibinfo{person}{Y. Zohar}.} \bibinfo{year}{2022}\natexlab{}.
\newblock \showarticletitle{{cvc5}: A Versatile and Industrial-Strength {SMT}
  Solver}. In \bibinfo{booktitle}{\emph{Tools and Algorithms for the
  Construction and Analysis of Systems (TACAS 2022)}}
  \emph{(\bibinfo{series}{Lecture Notes in Computer Science},
  Vol.~\bibinfo{volume}{13243})}. \bibinfo{publisher}{Springer},
  \bibinfo{address}{Cham}, \bibinfo{pages}{415--442}.
\newblock
\href{https://doi.org/10.1007/978-3-030-99524-9_24}{doi:\nolinkurl{10.1007/978-3-030-99524-9_24}}


\bibitem[Beer et~al\mbox{.}(2001)]%
        {beer2001}
\bibfield{author}{\bibinfo{person}{Ilan Beer}, \bibinfo{person}{Shoham
  Ben-David}, \bibinfo{person}{Cindy Eisner}, {and} \bibinfo{person}{Yoav
  Rodeh}.} \bibinfo{year}{2001}\natexlab{}.
\newblock \showarticletitle{Efficient Detection of Vacuity in Temporal Model
  Checking}.
\newblock \bibinfo{journal}{\emph{Formal Methods in System Design}}
  \bibinfo{volume}{18}, \bibinfo{number}{2} (\bibinfo{year}{2001}),
  \bibinfo{pages}{141--163}.
\newblock
\href{https://doi.org/10.1023/A:1008779610539}{doi:\nolinkurl{10.1023/A:1008779610539}}


\bibitem[Boldo et~al\mbox{.}(2010)]%
        {boldo2010}
\bibfield{author}{\bibinfo{person}{Sylvie Boldo},
  \bibinfo{person}{Fran{\c{c}}ois Cl{\'e}ment},
  \bibinfo{person}{Jean-Christophe Filli{\^a}tre}, \bibinfo{person}{Micaela
  Mayero}, \bibinfo{person}{Guillaume Melquiond}, {and} \bibinfo{person}{Pierre
  Weis}.} \bibinfo{year}{2010}\natexlab{}.
\newblock \showarticletitle{Formal Proof of a Wave Equation Resolution Scheme:
  The Method Error}. In \bibinfo{booktitle}{\emph{Interactive Theorem Proving
  (ITP 2010)}} \emph{(\bibinfo{series}{Lecture Notes in Computer Science},
  Vol.~\bibinfo{volume}{6172})}. \bibinfo{publisher}{Springer},
  \bibinfo{address}{Berlin, Heidelberg}, \bibinfo{pages}{147--162}.
\newblock
\href{https://doi.org/10.1007/978-3-642-14052-5_12}{doi:\nolinkurl{10.1007/978-3-642-14052-5_12}}


\bibitem[Crandall and Majda(1980)]%
        {crandallmajda1980}
\bibfield{author}{\bibinfo{person}{Michael~G. Crandall} {and}
  \bibinfo{person}{Andrew Majda}.} \bibinfo{year}{1980}\natexlab{}.
\newblock \showarticletitle{Monotone difference approximations for scalar
  conservation laws}.
\newblock \bibinfo{journal}{\emph{Math. Comp.}} \bibinfo{volume}{34},
  \bibinfo{number}{149} (\bibinfo{year}{1980}), \bibinfo{pages}{1--21}.
\newblock
\href{https://doi.org/10.1090/S0025-5718-1980-0551288-3}{doi:\nolinkurl{10.1090/S0025-5718-1980-0551288-3}}


\bibitem[de~Moura and Bj{\o}rner(2008)]%
        {z3}
\bibfield{author}{\bibinfo{person}{L. de Moura} {and} \bibinfo{person}{N.
  Bj{\o}rner}.} \bibinfo{year}{2008}\natexlab{}.
\newblock \showarticletitle{{Z3}: An Efficient {SMT} Solver}. In
  \bibinfo{booktitle}{\emph{Tools and Algorithms for the Construction and
  Analysis of Systems (TACAS 2008)}} \emph{(\bibinfo{series}{Lecture Notes in
  Computer Science}, Vol.~\bibinfo{volume}{4963})}.
  \bibinfo{publisher}{Springer}, \bibinfo{address}{Berlin, Heidelberg},
  \bibinfo{pages}{337--340}.
\newblock
\href{https://doi.org/10.1007/978-3-540-78800-3_24}{doi:\nolinkurl{10.1007/978-3-540-78800-3_24}}


\bibitem[de~Moura and Ullrich(2021)]%
        {lean4}
\bibfield{author}{\bibinfo{person}{Leonardo de Moura} {and}
  \bibinfo{person}{Sebastian Ullrich}.} \bibinfo{year}{2021}\natexlab{}.
\newblock \showarticletitle{The {L}ean 4 Theorem Prover and Programming
  Language}. In \bibinfo{booktitle}{\emph{Automated Deduction -- {CADE} 28}}
  \emph{(\bibinfo{series}{Lecture Notes in Computer Science},
  Vol.~\bibinfo{volume}{12699})}. \bibinfo{publisher}{Springer},
  \bibinfo{address}{Cham}, \bibinfo{pages}{625--635}.
\newblock
\href{https://doi.org/10.1007/978-3-030-79876-5_37}{doi:\nolinkurl{10.1007/978-3-030-79876-5_37}}


\bibitem[Farkas(1902)]%
        {farkas1902}
\bibfield{author}{\bibinfo{person}{Julius Farkas}.}
  \bibinfo{year}{1902}\natexlab{}.
\newblock \showarticletitle{Theorie der einfachen {U}ngleichungen}.
\newblock \bibinfo{journal}{\emph{Journal f{\"u}r die reine und angewandte
  Mathematik}}  \bibinfo{volume}{124} (\bibinfo{year}{1902}),
  \bibinfo{pages}{1--27}.
\newblock
\href{https://doi.org/10.1515/crll.1902.124.1}{doi:\nolinkurl{10.1515/crll.1902.124.1}}


\bibitem[Ganzha and Vorozhtsov(1999)]%
        {ganzha1999}
\bibfield{author}{\bibinfo{person}{Victor~G. Ganzha} {and}
  \bibinfo{person}{Evgenii~V. Vorozhtsov}.} \bibinfo{year}{1999}\natexlab{}.
\newblock \showarticletitle{Application of Computer Algebra Systems for
  Stability Analysis of Difference Schemes on Curvilinear Grids}.
\newblock \bibinfo{journal}{\emph{Journal of Symbolic Computation}}
  \bibinfo{volume}{28}, \bibinfo{number}{3} (\bibinfo{year}{1999}),
  \bibinfo{pages}{401--433}.
\newblock
\href{https://doi.org/10.1006/jsco.1999.0289}{doi:\nolinkurl{10.1006/jsco.1999.0289}}


\bibitem[Gorard and Hakim(2025)]%
        {shockconfidence2025}
\bibfield{author}{\bibinfo{person}{Jonathan Gorard} {and}
  \bibinfo{person}{Ammar Hakim}.} \bibinfo{year}{2025}\natexlab{}.
\newblock \bibinfo{title}{Shock with Confidence: Formal Proofs of Correctness
  for Hyperbolic Partial Differential Equation Solvers}.
\newblock \bibinfo{howpublished}{arXiv:2503.13877 [cs.LO]}.
\newblock
\href{https://doi.org/10.48550/arXiv.2503.13877}{doi:\nolinkurl{10.48550/arXiv.2503.13877}}


\bibitem[Gottlieb et~al\mbox{.}(2011)]%
        {gks2011}
\bibfield{author}{\bibinfo{person}{Sigal Gottlieb}, \bibinfo{person}{David~I.
  Ketcheson}, {and} \bibinfo{person}{Chi-Wang Shu}.}
  \bibinfo{year}{2011}\natexlab{}.
\newblock \bibinfo{booktitle}{\emph{Strong Stability Preserving {Runge--Kutta}
  and Multistep Time Discretizations}}.
\newblock \bibinfo{publisher}{World Scientific}, \bibinfo{address}{Singapore}.
\newblock
\showISBNx{9789814289269}


\bibitem[Harrison(2007)]%
        {harrison2007}
\bibfield{author}{\bibinfo{person}{John Harrison}.}
  \bibinfo{year}{2007}\natexlab{}.
\newblock \showarticletitle{Verifying Nonlinear Real Formulas Via Sums of
  Squares}. In \bibinfo{booktitle}{\emph{Theorem Proving in Higher Order Logics
  (TPHOLs 2007)}} \emph{(\bibinfo{series}{Lecture Notes in Computer Science},
  Vol.~\bibinfo{volume}{4732})}, \bibfield{editor}{\bibinfo{person}{Klaus
  Schneider} {and} \bibinfo{person}{Jens Brandt}} (Eds.).
  \bibinfo{publisher}{Springer}, \bibinfo{address}{Berlin, Heidelberg},
  \bibinfo{pages}{102--118}.
\newblock
\href{https://doi.org/10.1007/978-3-540-74591-4_9}{doi:\nolinkurl{10.1007/978-3-540-74591-4_9}}


\bibitem[Harten(1983)]%
        {harten1983}
\bibfield{author}{\bibinfo{person}{Ami Harten}.}
  \bibinfo{year}{1983}\natexlab{}.
\newblock \showarticletitle{High resolution schemes for hyperbolic conservation
  laws}.
\newblock \bibinfo{journal}{\emph{J. Comput. Phys.}} \bibinfo{volume}{49},
  \bibinfo{number}{3} (\bibinfo{year}{1983}), \bibinfo{pages}{357--393}.
\newblock
\href{https://doi.org/10.1016/0021-9991(83)90136-5}{doi:\nolinkurl{10.1016/0021-9991(83)90136-5}}


\bibitem[Hong et~al\mbox{.}(1997)]%
        {hongliskasteinberg1997}
\bibfield{author}{\bibinfo{person}{H. Hong}, \bibinfo{person}{R. Liska}, {and}
  \bibinfo{person}{S. Steinberg}.} \bibinfo{year}{1997}\natexlab{}.
\newblock \showarticletitle{Testing stability by quantifier elimination}.
\newblock \bibinfo{journal}{\emph{Journal of Symbolic Computation}}
  \bibinfo{volume}{24}, \bibinfo{number}{2} (\bibinfo{year}{1997}),
  \bibinfo{pages}{161--187}.
\newblock
\href{https://doi.org/10.1006/jsco.1997.0121}{doi:\nolinkurl{10.1006/jsco.1997.0121}}


\bibitem[H{\"u}ckelheim et~al\mbox{.}(2017)]%
        {hueckelheim2017}
\bibfield{author}{\bibinfo{person}{Jan H{\"u}ckelheim}, \bibinfo{person}{Ziqing
  Luo}, \bibinfo{person}{Fabio Luporini}, \bibinfo{person}{Navjot Kukreja},
  \bibinfo{person}{Michael Lange}, \bibinfo{person}{Gerard Gorman},
  \bibinfo{person}{Stephen Siegel}, \bibinfo{person}{Matthew Dwyer}, {and}
  \bibinfo{person}{Paul Hovland}.} \bibinfo{year}{2017}\natexlab{}.
\newblock \showarticletitle{Towards Self-Verification in Finite Difference Code
  Generation}. In \bibinfo{booktitle}{\emph{Proceedings of the First
  International Workshop on Software Correctness for HPC Applications
  (Correctness'17)}}. \bibinfo{publisher}{ACM}, \bibinfo{address}{New York,
  NY}, \bibinfo{pages}{42--49}.
\newblock
\href{https://doi.org/10.1145/3145344.3145488}{doi:\nolinkurl{10.1145/3145344.3145488}}


\bibitem[Ketcheson et~al\mbox{.}(2020)]%
        {nodepy2020}
\bibfield{author}{\bibinfo{person}{David~I. Ketcheson},
  \bibinfo{person}{Hendrik Ranocha}, \bibinfo{person}{Matteo Parsani},
  \bibinfo{person}{Umair~Bin Waheed}, {and} \bibinfo{person}{Yiannis
  Hadjimichael}.} \bibinfo{year}{2020}\natexlab{}.
\newblock \showarticletitle{{NodePy}: A package for the analysis of numerical
  {ODE} solvers}.
\newblock \bibinfo{journal}{\emph{Journal of Open Source Software}}
  \bibinfo{volume}{5}, \bibinfo{number}{55} (\bibinfo{year}{2020}),
  \bibinfo{pages}{2515}.
\newblock
\href{https://doi.org/10.21105/joss.02515}{doi:\nolinkurl{10.21105/joss.02515}}


\bibitem[Laurel et~al\mbox{.}(2025)]%
        {laurel2025phocus}
\bibfield{author}{\bibinfo{person}{Jacob Laurel}, \bibinfo{person}{Ignacio
  Laguna}, {and} \bibinfo{person}{Jan H{\"u}ckelheim}.}
  \bibinfo{year}{2025}\natexlab{}.
\newblock \showarticletitle{Synthesizing Sound and Precise Abstract
  Transformers for Nonlinear Hyperbolic {PDE} Solvers}.
\newblock \bibinfo{journal}{\emph{Proc. ACM Program. Lang.}}
  \bibinfo{volume}{9}, \bibinfo{number}{OOPSLA2} (\bibinfo{year}{2025}),
  \bibinfo{pages}{1063--1091}.
\newblock
\href{https://doi.org/10.1145/3763088}{doi:\nolinkurl{10.1145/3763088}}


\bibitem[Lax and Wendroff(1960)]%
        {laxwendroff1960}
\bibfield{author}{\bibinfo{person}{Peter Lax} {and} \bibinfo{person}{Burton
  Wendroff}.} \bibinfo{year}{1960}\natexlab{}.
\newblock \showarticletitle{Systems of conservation laws}.
\newblock \bibinfo{journal}{\emph{Communications on Pure and Applied
  Mathematics}} \bibinfo{volume}{13}, \bibinfo{number}{2}
  (\bibinfo{year}{1960}), \bibinfo{pages}{217--237}.
\newblock
\href{https://doi.org/10.1002/cpa.3160130205}{doi:\nolinkurl{10.1002/cpa.3160130205}}


\bibitem[Lax and Richtmyer(1956)]%
        {laxrichtmyer1956}
\bibfield{author}{\bibinfo{person}{P.~D. Lax} {and} \bibinfo{person}{R.~D.
  Richtmyer}.} \bibinfo{year}{1956}\natexlab{}.
\newblock \showarticletitle{Survey of the stability of linear finite difference
  equations}.
\newblock \bibinfo{journal}{\emph{Communications on Pure and Applied
  Mathematics}} \bibinfo{volume}{9}, \bibinfo{number}{2}
  (\bibinfo{year}{1956}), \bibinfo{pages}{267--293}.
\newblock
\href{https://doi.org/10.1002/cpa.3160090206}{doi:\nolinkurl{10.1002/cpa.3160090206}}


\bibitem[Levandovskyy and Martin(2012)]%
        {martin2012}
\bibfield{author}{\bibinfo{person}{Viktor Levandovskyy} {and}
  \bibinfo{person}{Bernd Martin}.} \bibinfo{year}{2012}\natexlab{}.
\newblock \showarticletitle{A Symbolic Approach to Generation and Analysis of
  Finite Difference Schemes of Partial Differential Equations}.
\newblock In \bibinfo{booktitle}{\emph{Numerical and Symbolic Scientific
  Computing: Progress and Prospects}},
  \bibfield{editor}{\bibinfo{person}{Ulrich Langer} {and}
  \bibinfo{person}{Peter Paule}} (Eds.). \bibinfo{publisher}{Springer},
  \bibinfo{address}{Vienna}, \bibinfo{pages}{123--156}.
\newblock
\href{https://doi.org/10.1007/978-3-7091-0794-2_7}{doi:\nolinkurl{10.1007/978-3-7091-0794-2_7}}
\newblock
\shownote{Preprint: arXiv:1007.4443 [math-ph], 2010}.


\bibitem[LeVeque(2002)]%
        {leveque2002}
\bibfield{author}{\bibinfo{person}{Randall~J. LeVeque}.}
  \bibinfo{year}{2002}\natexlab{}.
\newblock \bibinfo{booktitle}{\emph{Finite Volume Methods for Hyperbolic
  Problems}}.
\newblock \bibinfo{publisher}{Cambridge University Press},
  \bibinfo{address}{Cambridge, UK}.
\newblock
\showISBNx{9780521810876}
\href{https://doi.org/10.1017/CBO9780511791253}{doi:\nolinkurl{10.1017/CBO9780511791253}}


\bibitem[McConnell et~al\mbox{.}(2011)]%
        {mcconnell2011}
\bibfield{author}{\bibinfo{person}{R.~M. McConnell}, \bibinfo{person}{K.
  Mehlhorn}, \bibinfo{person}{S. N{\"a}her}, {and} \bibinfo{person}{P.
  Schweitzer}.} \bibinfo{year}{2011}\natexlab{}.
\newblock \showarticletitle{Certifying algorithms}.
\newblock \bibinfo{journal}{\emph{Computer Science Review}}
  \bibinfo{volume}{5}, \bibinfo{number}{2} (\bibinfo{year}{2011}),
  \bibinfo{pages}{119--161}.
\newblock
\href{https://doi.org/10.1016/j.cosrev.2010.09.009}{doi:\nolinkurl{10.1016/j.cosrev.2010.09.009}}


\bibitem[Mishra et~al\mbox{.}(2023)]%
        {mishranotes2023}
\bibfield{author}{\bibinfo{person}{Siddhartha Mishra},
  \bibinfo{person}{Ulrik~S. Fjordholm}, {and} \bibinfo{person}{R{\'e}mi
  Abgrall}.} \bibinfo{year}{2023}\natexlab{}.
\newblock \bibinfo{title}{Numerical methods for conservation laws and related
  equations}.
\newblock \bibinfo{howpublished}{Lecture notes, course MAT4301, University of
  Oslo, autumn 2023 course copy}.
\newblock
\urldef\tempurl%
\url{https://www.uio.no/studier/emner/matnat/math/MAT4301/h23/numcl_notes.pdf}
\showURL{%
\tempurl}
\newblock
\shownote{Accessed December 2026}.


\bibitem[Rusanov(1962)]%
        {rusanov1961}
\bibfield{author}{\bibinfo{person}{V.~V. Rusanov}.}
  \bibinfo{year}{1962}\natexlab{}.
\newblock \showarticletitle{The calculation of the interaction of
  non-stationary shock waves and obstacles}.
\newblock \bibinfo{journal}{\emph{U. S. S. R. Comput. Math. and Math. Phys.}}
  \bibinfo{volume}{1}, \bibinfo{number}{2} (\bibinfo{year}{1962}),
  \bibinfo{pages}{304--320}.
\newblock
\href{https://doi.org/10.1016/0041-5553(62)90062-9}{doi:\nolinkurl{10.1016/0041-5553(62)90062-9}}
\newblock
\shownote{English translation}.


\bibitem[Solovyev and Hales(2013)]%
        {solovyev2013}
\bibfield{author}{\bibinfo{person}{Alexey Solovyev} {and}
  \bibinfo{person}{Thomas~C. Hales}.} \bibinfo{year}{2013}\natexlab{}.
\newblock \showarticletitle{Formal Verification of Nonlinear Inequalities with
  {T}aylor Interval Approximations}. In \bibinfo{booktitle}{\emph{NASA Formal
  Methods (NFM 2013)}} \emph{(\bibinfo{series}{Lecture Notes in Computer
  Science}, Vol.~\bibinfo{volume}{7871})}. \bibinfo{publisher}{Springer},
  \bibinfo{address}{Berlin, Heidelberg}, \bibinfo{pages}{383--397}.
\newblock
\showeprint[arxiv]{1301.1702}
\href{https://doi.org/10.1007/978-3-642-38088-4_26}{doi:\nolinkurl{10.1007/978-3-642-38088-4_26}}


\bibitem[Sweby(1984)]%
        {sweby1984}
\bibfield{author}{\bibinfo{person}{P.~K. Sweby}.}
  \bibinfo{year}{1984}\natexlab{}.
\newblock \showarticletitle{High resolution schemes using flux limiters for
  hyperbolic conservation laws}.
\newblock \bibinfo{journal}{\emph{SIAM J. Numer. Anal.}} \bibinfo{volume}{21},
  \bibinfo{number}{5} (\bibinfo{year}{1984}), \bibinfo{pages}{995--1011}.
\newblock
\href{https://doi.org/10.1137/0721062}{doi:\nolinkurl{10.1137/0721062}}


\bibitem[Tadmor(1987)]%
        {tadmor1987}
\bibfield{author}{\bibinfo{person}{Eitan Tadmor}.}
  \bibinfo{year}{1987}\natexlab{}.
\newblock \showarticletitle{The numerical viscosity of entropy stable schemes
  for systems of conservation laws. {I}}.
\newblock \bibinfo{journal}{\emph{Math. Comp.}} \bibinfo{volume}{49},
  \bibinfo{number}{179} (\bibinfo{year}{1987}), \bibinfo{pages}{91--103}.
\newblock
\href{https://doi.org/10.1090/S0025-5718-1987-0890255-3}{doi:\nolinkurl{10.1090/S0025-5718-1987-0890255-3}}


\bibitem[Tekriwal et~al\mbox{.}(2021)]%
        {tekriwal2021}
\bibfield{author}{\bibinfo{person}{Mohit Tekriwal}, \bibinfo{person}{Karthik
  Duraisamy}, {and} \bibinfo{person}{Jean-Baptiste Jeannin}.}
  \bibinfo{year}{2021}\natexlab{}.
\newblock \showarticletitle{A Formal Proof of the {L}ax Equivalence Theorem for
  Finite Difference Schemes}. In \bibinfo{booktitle}{\emph{NASA Formal Methods
  (NFM 2021)}} \emph{(\bibinfo{series}{Lecture Notes in Computer Science},
  Vol.~\bibinfo{volume}{12673})}. \bibinfo{publisher}{Springer},
  \bibinfo{address}{Cham}, \bibinfo{pages}{322--339}.
\newblock
\href{https://doi.org/10.1007/978-3-030-76384-8_20}{doi:\nolinkurl{10.1007/978-3-030-76384-8_20}}


\bibitem[{The mathlib Community}(2020)]%
        {mathlib2020}
\bibfield{author}{\bibinfo{person}{{The mathlib Community}}.}
  \bibinfo{year}{2020}\natexlab{}.
\newblock \showarticletitle{The {L}ean Mathematical Library}. In
  \bibinfo{booktitle}{\emph{Proceedings of the 9th ACM SIGPLAN International
  Conference on Certified Programs and Proofs (CPP 2020)}}.
  \bibinfo{publisher}{ACM}, \bibinfo{address}{New York, NY},
  \bibinfo{pages}{367--381}.
\newblock
\href{https://doi.org/10.1145/3372885.3373824}{doi:\nolinkurl{10.1145/3372885.3373824}}


\bibitem[Wirth(1980)]%
        {wirth1980}
\bibfield{author}{\bibinfo{person}{M.~C. Wirth}.}
  \bibinfo{year}{1980}\natexlab{}.
\newblock \bibinfo{booktitle}{\emph{Automation of computational physics
  [{VECT}, {FDIFF}, {FSTAB}, {MACTRAN}, in {LISP} and {MACSYMA}]}}.
\newblock \bibinfo{type}{{T}echnical {R}eport} UCRL-52996.
  \bibinfo{institution}{Lawrence Livermore Laboratory, University of
  California}, \bibinfo{address}{Livermore, CA}.
\newblock
\urldef\tempurl%
\url{https://www.osti.gov/biblio/6752044}
\showURL{%
\tempurl}
\newblock
\shownote{OSTI ID 6752044}.


\end{thebibliography}
\end{document}